\documentclass[11pt,a4paper]{article}

\usepackage{graphicx}
\usepackage[T1]{fontenc}
\usepackage[utf8]{inputenc}
\usepackage{geometry}
\usepackage{booktabs}
\usepackage{array}
\usepackage{float}
\usepackage{listings}
\usepackage{xcolor}
\usepackage{tabularx}
\usepackage{xltabular}
\usepackage{xurl}
\usepackage{hyperref}
\usepackage{dirtytalk}
\usepackage[font=small,labelfont=bf]{caption}
\title{Multilingual Wikipedia Academic References Dataset}
\author{
    Arie Stoliarsky$^{1}$, 
    Rona Aviram$^{2}$,
    Teddy Lazebnik$^{1,3,*}$ \\
    \small $^{1}$Department of Information Systems, University of Haifa, Haifa, Israel \\
    \small $^{2}$Department of Communication Studies, Ben-Gurion University of the Negev, Beer Sheva, Israel \\
    \small $^{3}$Department of Computing, Jonkoping University, Jonkoping, Sweden \\
    \small $^{*}$Corresponding author: teddy.lazebnik@ju.se
}
\date{}

\begin{document}

\maketitle

\begin{abstract}
Scholarly references in Wikipedia play an important role in connecting public knowledge with academic research, yet these references are not evenly represented across language editions and are often difficult to study at scale. We present \textit{Multilingual Wikipedia Academic References Dataset}, a dataset of references extracted from the 2025 Wikipedia dumps of six language editions: English, French, German, Russian, Japanese, and Hebrew. Academic reference templates were identified in Wikipedia articles and linked, where possible, to publication records in OpenAlex using Digital Object Identifiers and PubMed identifiers. Each record preserved the Wikipedia language edition, page information, revision metadata, parsed reference fields, and, for matched records, structured bibliographic metadata from OpenAlex. The dataset includes both references successfully matched to scholarly records and references that could not be resolved, enabling users to study not only where academic literature is cited in Wikipedia, but also where citation metadata remains incomplete or inconsistent. This resource supports research on the public use of scholarly literature, cross-lingual differences in Wikipedia sourcing, knowledge gaps between language editions, and the development of tools for citation enrichment and bibliographic data quality assessment.
\end{abstract}

\section{Background \& Summary}
Scholarly publications are increasingly used beyond specialist research communities \cite{ovadia2013social,weller2014social}. They appear in public encyclopedias, educational resources, news articles, policy documents, and other online information environments \cite{yu2023can}. Wikipedia is one of the most visible examples of this broader circulation of academic knowledge \cite{konig2013wikipedia}. Its articles are written and maintained by volunteer editors, and references to scholarly works help support core encyclopedic principles such as verifiability and neutrality. As a result, Wikipedia's references provide a valuable record of how academic literature enters public-facing knowledge systems \cite{jiro2022dataset}.

Wikipedia, however, is not a homogeneous entity. It is composed of many language editions, each maintained by an independent editorial community. These communities may differ in the topics they cover, the sources they use, the citation templates they use, and the extent to which references are linked to persistent scholarly identifiers \cite{uryu2026biowikinet}. Although English Wikipedia is often treated as the main reference point in computational and bibliometric studies, it represents only one part of the wider multilingual Wikipedia ecosystem \cite{taylor2025evaluatingdiversity,bao_omnipedia_2012,ribe_wiki_gap_2018,roy_asymetry_wiki_2022}. Studying references across languages is therefore important for understanding which scholarly works are visible to different linguistic communities and which gaps in public scientific knowledge may occur.

Previous studies have examined scholarly references in Wikipedia and have provided important tools for extracting citations or studying their growth over time \cite{lewoniewski_ref_analysis_2017,kokash_wikipedia_2025,benjakob_wikipedia_2022,gopfert2025wiki}. However, much of this work has either focused on a single language edition, relied mainly on specific identifiers, or treated multilingual Wikipedia at a relatively aggregated level. A reusable record-level dataset that links references from multiple Wikipedia language editions to a common open bibliographic source can support more detailed comparisons of scholarly visibility across languages.

To address this need, we prepared a dataset of academic references extracted from the 2025 Wikipedia dumps of six language editions: English, French, German, Russian, Japanese, and Hebrew. The dataset was constructed by identifying reference templates in Wikipedia articles and linking them, when possible, to publication records in OpenAlex using Digital Object Identifiers (DOIs) and PubMed identifiers (PMIDs). OpenAlex was selected as the bibliographic backbone because it provides an open catalogue of scholarly works and integrates records from multiple sources, including Crossref, PubMed, DataCite, arXiv, and institutional repositories \cite{priem_openalex_2022,hendricks_crossref_2020,culbert_reference_2025,cespedes_evaluating_2025}.

Each record preserves information about the Wikipedia source of the reference, including the language edition, page identifier, page title, revision identifier, template name, and parsed reference fields such as title, authors, and URLs  (Uniform Resource Locator). For references that could be matched to OpenAlex, the dataset also includes structured bibliographic metadata for the corresponding scholarly work. References that could not be resolved are retained rather than discarded. This design allows users to study not only successfully matched scholarly citations, but also incomplete, inconsistent, or language-specific citation practices that may otherwise be hidden in analyses based only on clean identifier matches.

The dataset supports several forms of reuse. Scientometric and altmetric researchers can use it to examine the public visibility of scholarly works across Wikipedia language editions. Wikipedia researchers and editors can use it to identify citation gaps, metadata inconsistencies, and opportunities for cross-language enrichment. Researchers in information retrieval and natural language processing can use the dataset to evaluate multilingual citation extraction, bibliographic matching, and reference quality assessment. 

\section*{Methods}
\begin{figure}[H]
    \centering
    \includegraphics[width=1\textwidth]{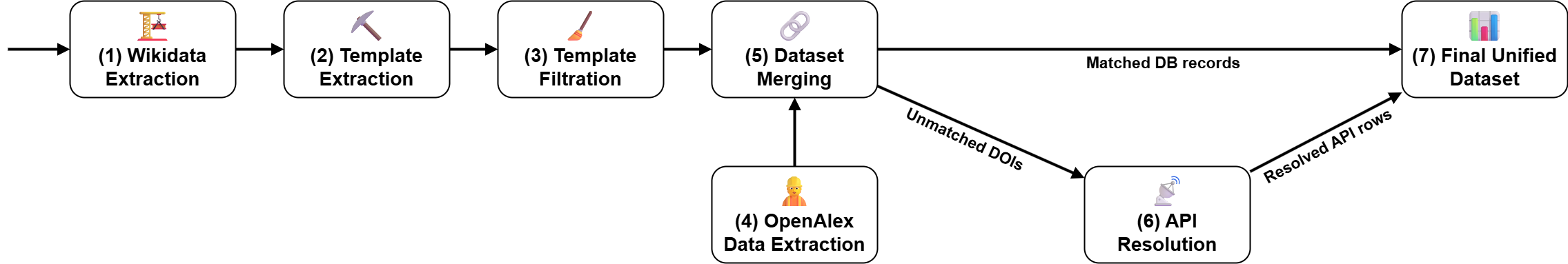}
    \caption{A schematic view of the used workflow. Steps 1–3 detail the extraction and filtration of wikitext templates from Wikipedia dumps to isolate and classify valid citations. Step 4 represents the parallel extraction of publication metadata from an OpenAlex snapshot. Step 5 highlights the deterministic merging of these datasets, linking records via DOIs and PMIDs. Unmatched records are subsequently queried using the OpenAlex API, as it offers an alternative method to obtain the missing details. (Step 6) before being appended to the successfully matched records to form the final unified dataset (Step 7).}
    \label{fig:full_flow}
\end{figure}

The dataset was constructed through a multi-stage pipeline that transforms Wikipedia articles content across several languages into structured records of academic references linked to external bibliographic metadata. Fig.~\ref{fig:full_flow} summarizes the main steps used in the proposed workflow. First, we selected six Wikipedia language editions and identified the pool of overlapping articles between these editions. Second, we extracted article content and page-level metadata from the 2025 Wikimedia dumps. Third, we parsed the wikitext of each article to identify and extract reference templates. Following that, we filtered and classified these templates according to their bibliographic content and the availability of persistent identifiers (to be described in the following sections). Next, we processed OpenAlex work records to obtain structured scholarly metadata and identifier fields. Afterward, we linked Wikipedia references to OpenAlex records using deterministic matching based on DOI (Digital Object Identifier) and PMID (PubMed IDentifier) identification matching, followed by API (Application Programming Interface) based resolution for selected unmatched DOI records. Finally, we organized the resulting records into matched and unmatched output files, preserving both successfully resolved scholarly references and unresolved citation templates for downstream analyses.

Notably, several terms used throughout the workflow are specific to the Wikimedia and OpenAlex data structures. Wikipedia articles are written in \textit{wikitext}, which includes reusable markup elements known as \textit{templates}. These templates allow editors to insert standardized, parameterized content into pages; citation templates such as \texttt{cite journal}, \texttt{cite book}, and \texttt{cite web} are common examples. In this study, we focus on \textit{reference templates}, meaning templates that describe external sources and may contain bibliographic fields such as titles, author names, URLs, DOIs, PMIDs, ISBNs  (International Standard Book Number), or other identifiers. Article content and page-level metadata were obtained from official Wikimedia database dumps, including XML (eXtensible Markup Language) dumps containing article text and SQL (Structured Query Language) dumps containing auxiliary tables such as \texttt{pageprops} and \texttt{langlinks}. The \texttt{wikibase item} field in these metadata tables links corresponding pages across Wikipedia language editions and was therefore used to construct the multilingual pool of aligned articles. The extracted reference templates were then matched, where possible, to \textit{OpenAlex works}, which are publication-level records in OpenAlex representing scholarly outputs such as journal articles, books, chapters, and preprints.

\subsection*{Wikimedia dump extraction and multilingual page pool construction}
All Wikipedia-derived data used in this study were obtained from the publicly available Wikimedia Foundation database backup dumps, available at \href{https://dumps.wikimedia.org/backup-index.html}{https://dumps.wikimedia.org/backup-index.html}. These dumps were used to retrieve both article content, from which reference templates were extracted, and page-level metadata required for cross-language alignment. We focused on six Wikipedia language editions: English, French, German, Russian, Japanese, and Hebrew. For each edition, we used the latest available 2025 dump release at the time of collection, corresponding to the December 20, 2025 dump version. The selected editions varied substantially in size: English Wikipedia contained 12,883,169 pages, French Wikipedia contained 4,049,956 pages, German Wikipedia contained 3,870,772 pages, Russian Wikipedia contained 3,223,240 pages, Japanese Wikipedia contained 2,091,585 pages, and Hebrew Wikipedia contained 753,239 pages. This range provided both large, globally used Wikipedia editions and a smaller language edition, allowing the dataset to capture variation in citation practices across differently sized editorial communities.

To construct a multilingual pool of aligned articles, we used the page-level metadata available in the Wikimedia SQL dumps. For each language edition, we extracted the \texttt{page props} table and loaded it into a MariaDB instance, whose SQL dialect is compatible with the Wikimedia dump format. This table contains metadata associated with each page, including the \texttt{wikibase item} field. The \texttt{wikibase item} links a Wikipedia page to its corresponding Wikidata entity and therefore provides a language-independent identifier for pages that describe the same topic across different Wikipedia editions. After comparing the sizes of the six selected language editions, we used Hebrew Wikipedia as the starting point for cross-language alignment because it contained the smallest number of pages. We then extracted the \texttt{langlinks} table from the Hebrew dump to identify articles that had corresponding pages in all five other selected language editions. This procedure produced a shared multilingual article pool of 92,656 articles available in English, French, German, Russian, Japanese, and Hebrew.

\subsection*{Wikipedia template extraction}
Article content was retrieved from the Wikimedia multi-stream XML dumps for each of the six selected language editions. These dumps contain page-level metadata and the latest revision text for each article, and their multi-stream structure allows the files to be processed in smaller partitions rather than as a single monolithic corpus. For each article in the multilingual page pool, we extracted the page identifier, page title, revision identifier, and wikitext content.

The wikitext of each article was parsed using the Python programming language using the \texttt{wikitextparser} library \cite{dohrn2011design}. All templates embedded in the article text were extracted, regardless of their type, in order to preserve the full template environment from which reference templates were later identified. Each extracted template was stored together with its source language edition, page identifier, page title, revision identifier, template name, and raw template content. The extraction was performed separately for each multi-stream partition, and the resulting records were written to Apache Parquet files. This partitioned storage design reduced memory requirements during processing and allowed subsequent filtering and aggregation steps to be performed efficiently.

\begin{figure}[H]
\centering
\includegraphics[width=0.99\linewidth]{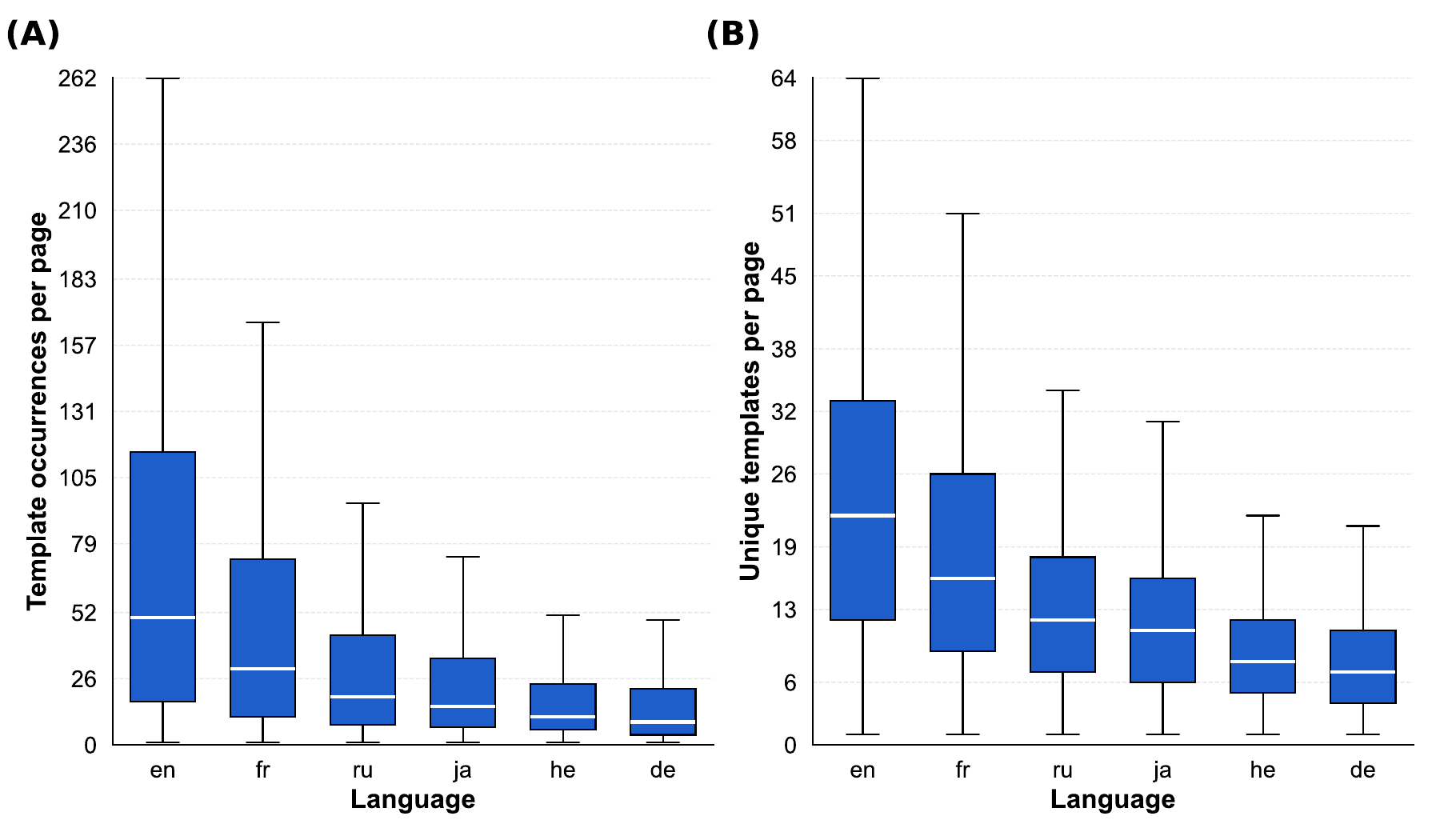}
\caption{Extracted template occurrences and unique template counts per page by language. \textbf{(A)} Distribution of the total number of template occurrences per article in the English (en), French (fr), Russian (ru), Japanese (ja), Hebrew (he), and German (de) Wikipedia editions. \textbf{(B)} Distribution of the number of unique template names per article across the same language editions.}
\label{fig:template_extract_counts}
\end{figure}

The initial extraction step produced a broad multilingual template corpus rather than a citation-only dataset. This was necessary because Wikipedia language editions differ in their use of templates, citation conventions, and template names. Retaining the full set of extracted templates before applying citation-specific filters made it possible to compare template usage across languages and to avoid excluding language-specific reference structures at an early stage. The distribution of extracted templates is summarized in Fig.~\ref{fig:template_extract_counts}, which shows both the total number of template occurrences per page and the number of unique template types per page across the six language editions. These distributions provide an overview of the scale and structural diversity of the template pool used in the subsequent filtration and classification steps.

\subsection*{Template filtration and citation classification}
\begin{figure}[H]
\centering
\includegraphics[width=0.99\linewidth]{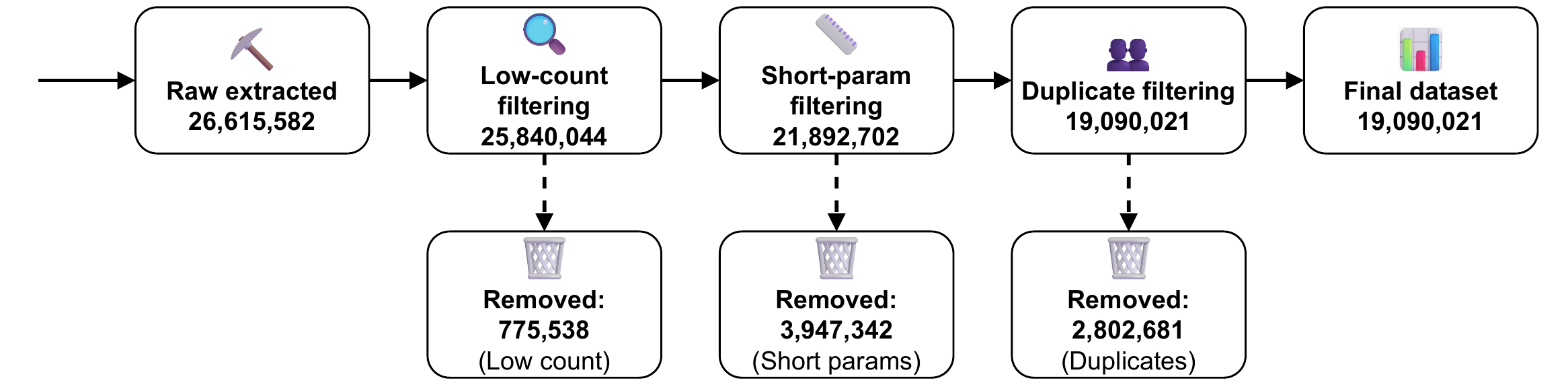}
\caption{The sequential exclusion criteria applied to the raw extracted templates. }
\label{fig:filtration_count}
\end{figure}

The complete template extraction step produced a broad set of template records, many of which did not contain bibliographic information. We therefore applied a sequence of filtering and classification steps to distinguish candidate academic references from other forms of Wikipedia markup, see Fig.~\ref{fig:filtration_count}. First, templates with very short content were removed, as template classes with an average string length below eight characters were unlikely to contain meaningful reference metadata. We also removed rare template types that appeared fewer than 25 times within a language edition, because these were less generalizable for rule-based classification. Additional filtering steps removed templates with insufficient parameters and duplicate records. Starting from 26.6 million extracted template records, these steps reduced the corpus to 19.1 million records retained for citation-oriented classification.

The retained templates were then classified using a rule-based procedure based on regular expressions. The purpose of this step was not to assign a final scholarly status to every template, but to route records into appropriate downstream processing paths. The regular expressions searched for citation arguments and identifiers commonly used in Wikimedia citation templates, including DOIs, PMIDs, ISBNs, arXiv identifiers, JSTOR identifiers, and URLs. Each template was assigned to one of five broad categories: journal, book, other scholarly or persistent identifier, web, or unknown. The classification rules and their operational interpretation are shown in Table~\ref{tab:regexp_classification}.

\begin{table}[H] \centering \footnotesize \renewcommand{\arraystretch}{0.85} \caption{Sequential Regular Expression Pipeline and Rule-sets for Categorizing Unstructured Template Data.} \label{tab:regexp_classification} 
\begin{tabular}{l l >{\raggedright\arraybackslash}p{4.5cm} >{\raggedright\arraybackslash}p{6.5cm}} \hline \hline 
\textbf{Sequence} & \textbf{Category} & \textbf{Regular expression (Regex)} & \textbf{Operational definition} \\ \hline \hline 1 & Journal & \texttt{\textbackslash b(doi|pmid|jstor|pmc|} \newline \texttt{arxiv|eprint|biorxiv|} \newline \texttt{citeseerx|ssrn)\textbackslash b} & Templates containing standardized academic metadata keys across peer-reviewed indices and preprint repositories. \\ \addlinespace 2 & Book & \texttt{\textbackslash b(isbn|isbn13|asin|} \newline \texttt{lccn|oclc|ol|sbn)\textbackslash b} & Templates conforming to international monographic and library cataloging standards. \\ \addlinespace 3 & Other & \texttt{\textbackslash b(bibcode|hdl|jfm|mr|} \newline \texttt{rfc|s2cid|zbl|issn|} \newline \texttt{eissn)\textbackslash b} & Templates referencing domain-specific citation keys and persistent digital identifiers (PIDs) falling outside standard monographic cataloging. \\ \addlinespace 4 & Web & \texttt{https?://[\^{}\textbackslash s"'\textless\textgreater]+} & Lexical syntax optimized for web-resource extraction, operationalized to isolate absolute HTTP/HTTPS Uniform Resource Locators (URLs). \\ \addlinespace 5 & Unknown & & Templates failing to exhibit targeted lexical signatures, systematically segregated into a residual category (Unclassified). \\ \hline\hline \end{tabular} \end{table}

After this initial classification, we selected candidate academic references for OpenAlex matching. Templates classified as journal or book records were retained, together with templates whose names corresponded to common academic citation structures, including \texttt{citation}, \texttt{cite journal}, and \texttt{cite conference}. For each selected template, the available bibliographic fields were parsed into a structured representation, including reference title, author names, URLs, and persistent identifiers where available. Particular attention was given to DOIs and PMIDs, because these identifiers support deterministic matching to OpenAlex work records.

The parsed templates were then separated into three processing groups according to their completeness and suitability for external linkage. \textit{Clean reference templates} were records that contained a DOI or PMID and could therefore be matched directly against OpenAlex using persistent identifiers. \textit{Messy reference templates} were records that appeared to describe academic references but lacked a DOI or PMID while retaining partial bibliographic information, such as a title or author field. These records were not matched deterministically in the present workflow, but were preserved to support future bibliographic entity-resolution tasks \cite{binette2022almost}. \textit{Non-citable templates} were records that did not represent academic references or lacked the minimal metadata required for bibliographic matching. These records were excluded from the OpenAlex linkage pipeline but retained in the published unmatched file to document the full output of the extraction and filtering process.

\begin{figure}[htbp]
\centering
\includegraphics[width=1\linewidth]{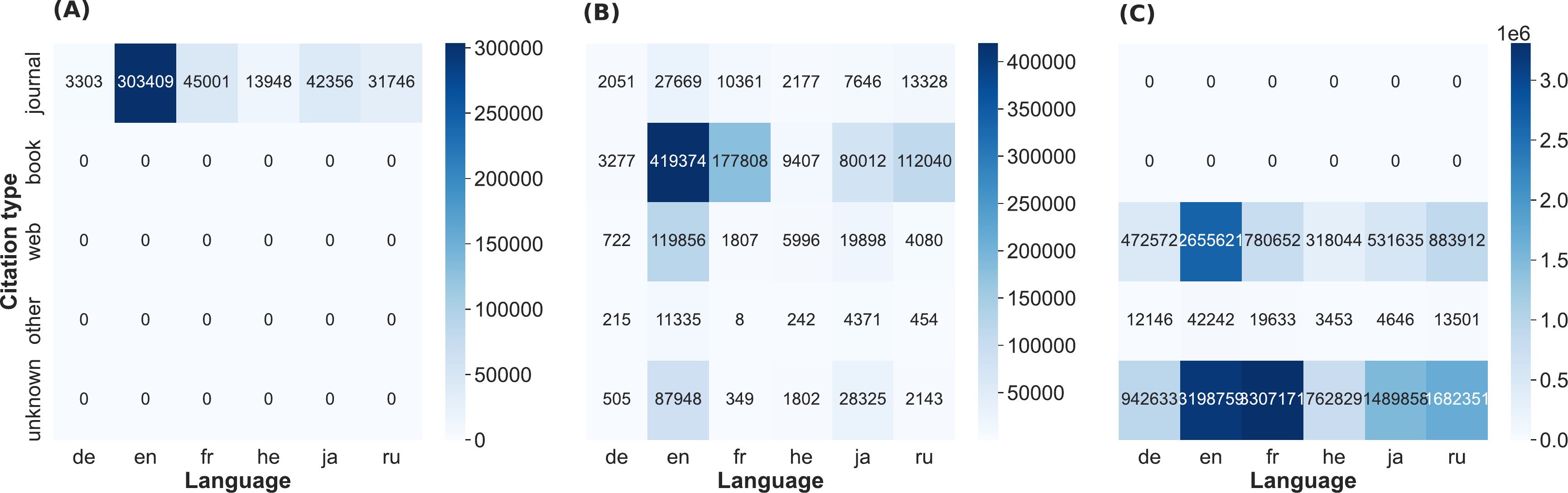}
\caption{The heatmaps show the absolute number of templates assigned to each processing group: (A) clean reference templates, (B) messy reference templates, and (C) non-citable templates. Within each panel, records are stratified by citation category and Wikipedia language edition.}
\label{fig:classification_heatmap}
\end{figure}

The distribution of records across these three processing groups is shown in Fig.~\ref{fig:classification_heatmap}. The figure reports template counts by processing group, citation category, and Wikipedia language edition, providing an overview of the volume of records routed to each stage of the linkage workflow.

\subsection*{OpenAlex data extraction}
OpenAlex was used as the external bibliographic source for resolving Wikipedia reference templates into structured scholarly records. OpenAlex is an open bibliographic index that describes scholarly works and their relationships to authors, venues, institutions, and other research entities \cite{priem_openalex_2022}. It aggregates metadata from several sources, including Crossref, PubMed, DataCite, arXiv, and institutional repositories, and provides persistent identifiers for many publication records. For the purposes of this study, the most relevant OpenAlex entity type was the \texttt{works} entity, which represents publication-level records such as journal articles, books, book chapters, conference papers, and preprints. The OpenAlex works data were obtained from the public OpenAlex snapshot hosted on Amazon Web Services Simple Storage Service (AWS S3), available through the \texttt{s3://openalex} bucket. The snapshot is organized by entity type and distributed as gzip-compressed JSON (\textbf{J}ava\textbf{S}cript \textbf{O}bject \textbf{N}otation) Lines files. Rather than downloading the full OpenAlex database as a single file, we processed the \texttt{works} files in batches, following the partitioning structure of the snapshot. This approach allowed the extraction to be performed in parallel and reduced the memory requirements of downstream processing. For each OpenAlex work record, we retained the fields required for matching and downstream bibliographic analysis. These included the OpenAlex work identifier, publication title, DOI, PMID where available, publication year, work type, source or venue identifiers, author identifiers, and institutional links. The extraction focused on fields that could either support deterministic linkage to Wikipedia references or provide structured metadata after a match was established. Records were parsed in Python, and the selected fields were written to Apache Parquet files using \texttt{Polars}. Both partitioned intermediate files and a concatenated version of the processed OpenAlex works corpus were retained, allowing the matching workflow to be executed either in smaller batches or against the combined processed dataset.

\subsection*{Dataset merging and alignment}
\label{subsec:dataset_merging}
The final linkage step was to align the cleaned Wikipedia reference templates with the processed OpenAlex works corpus. We restricted deterministic matching to records classified as clean reference templates, because these contained at least one persistent identifier suitable for direct comparison. The matching workflow was implemented as a batch process and executed on a high-performance computing cluster. Each processed OpenAlex works batch was loaded with \texttt{Polars} as a lazy data frame, allowing joins to be planned and executed efficiently while limiting memory use.

Matching was performed sequentially using the identifiers available in both datasets. Wikipedia reference records were first matched to OpenAlex works by DOI. Records that did not match by DOI, or for which no DOI was available, were then matched by PMID. Each successful batch-level match was written to an intermediate Apache Parquet file, and the intermediate outputs were concatenated after all jobs completed. This procedure produced a database-matched set of Wikipedia references linked to OpenAlex work records.

To improve coverage, we applied an additional API-based resolution step to clean reference templates that remained unmatched after the database-level join. This step was limited to records with DOIs, because DOI-based lookup is directly supported by the OpenAlex API. For each unresolved DOI, the pipeline queried the OpenAlex API and, when a matching work was returned, parsed the response into the same schema used for the processed OpenAlex snapshot. These API-resolved records were then combined with the database-matched records.

The matched output from both linkage stages was stored in a parquet file. This file contains Wikipedia reference records that were successfully linked to OpenAlex works and includes both the original Wikipedia-derived fields and the matched OpenAlex metadata. Records that were not linked to OpenAlex were preserved in a companion file. This unmatched file includes messy reference templates, non-citable templates, and clean reference templates that could not be resolved by either the snapshot-based join or the API-based lookup. Together, these two files preserve the full outcome of the extraction, classification, and linkage workflow.

\section*{Data Records}
The dataset comprises two tabular files stored in Apache parquet format, accessible via Zenodo \cite{stoliarsky2026multilingual}. Notably, the Parquet format was selected to facilitate highly efficient parallel computing \cite{basani2024optimizing,zeng2023}. Furthermore, this format was chosen because it ensures broad standardization across different analytical tools and provides highly optimized data compression, making it ideal for large-scale storage and analysis. Both files are provided in a flat, two-dimensional structure.  

\subsection*{Matched references file}
This file contains the foundational dataset extracted from the Wikimedia wiki dumps. Following the parsing process as detailed in the \textit{Methods} section, the dataset contains all Wikimedia templates that did not receive a valid reference in OpenAlex. A complete dictionary defining the schema, including the 7 shared variable names, data types, brief descriptions, and sample values, is provided in Table \ref{tab:file1_schema}. Standard terms are used where possible, and any bespoke variable names are explicitly defined.

\begin{table}[H]
\centering
\caption{Data dictionary for the 10-field schema of the non-merged templates.}
\label{tab:file1_schema}
\renewcommand{\arraystretch}{1.2} 
\begin{tabularx}{\textwidth}{@{} l l X p{0.3\linewidth} @{}}
\toprule
\textbf{Field Name} & \textbf{Type} & \textbf{Description} & \textbf{Example} \\
\midrule
row\_id & Integer & Unique numeric identifier for the template. & 4774423\\
language & String & The language identifier of the original wiki & "en" \\
page\_id & Integer & A numerical identifier of the page the template is located in, in that wiki. & 9460581\\
page\_title & String & The title of the page the template is located in. & "Thomas Cook Group"\\
revision\_id & Integer & The identifier of the latest revision done to the page. & 1322893999\\
template\_name & String & The name of the template as defined by the editor that wrote it. & "cite web" \\
wikimedia\_template\_content& String & The content of the template, as extracted from the page, parsed to a JSON string for easier processing & 
\texttt{\{"last1": "Kleinman", "first1": "Mark", "title": "Thomas Cook: Chinese owner plots relaunch in eye of pandemic storm", "url": "https://news.sky.com/story/chinese-owner-plots-thomas-cook-relaunch-in-eye-of-pandemic-storm-12065825", "website": "[[Sky News]]", "access-date": "27 April 2021", "language": "en", "date": "7 September 2020"\}}\\
title & String & The title of the reference, extracted from the wikimedia\_template\_content value.& "Thomas Cook: Chinese owner plots relaunch in eye of pandemic storm"\\
authors & List[String]& A list authors and co-authors of the reference.& \texttt{["Mark Kleinman"]}\\
urls& List[String]& A list of extracted urls, according to \verb|{'https?://[^\s"\'<>]+'}| regular expression logic.& \texttt{["https://news.sky.com/story/chinese-owner-plots-thomas-cook-relaunch-in-eye-of-pandemic-storm-12065825"]}\\
\bottomrule
\end{tabularx}
\end{table}

\subsection*{Extended references file}
The second file expands upon the initial observations. To avoid redundancy, it is important to note that the first 7 fields in this file are completely identical in name, type, and definition to those outlined in Table \ref{tab:file1_schema}. In addition, Table \ref{tab:file2_schema} describes the remaining OpenAlex metadata fields that are unique to this specific file. 

\renewcommand{\arraystretch}{1.2}
\begin{xltabular}{\textwidth}{@{} l l X X @{}}

\caption{Data dictionary for the unique fields in the second dataset. The first 7 fields are identical to Table 2.}
\label{tab:file2_schema} \\
\toprule
\textbf{Field Name} & \textbf{Type} & \textbf{Description} & \textbf{Example} \\
\midrule
\endfirsthead

\multicolumn{4}{c}%
{{\bfseries \tablename\ \thetable{} -- Continued from previous page}} \\
\toprule
\textbf{Field Name} & \textbf{Type} & \textbf{Description} & \textbf{Example} \\
\midrule
\endhead

\bottomrule
\multicolumn{4}{r}{{Continued on next page}} \\
\endfoot

\bottomrule
\endlastfoot

citation\_type & String & The template's classification according to our algorithm. & "journal" \\
title\_wikipedia & String & The title of the work as extracted from the wikimedia template. & "Glutamine: the emperor or his clothes?" \\
id\_type & String & This field specifies which identifier to use for matching a reference with an OpenAlex Work record. & "pmid" \\
doi & String & The DOI identifier as extracted from the wikimedia template. & "null" \\
pmid & String & The PubMed ID (PMID) identifier as extracted from the wikimedia template. & "11533293" \\
openalex\_id & String & The unique identifier for the referenced work within the OpenAlex database. & \url{https://openalex.org/W1934304212} \\
openalex\_work\_title & String & The title of the work as recorded by OpenAlex & "Glutamine: The Emperor or His Clothes?" \\
publication\_date & Date (as String) & The publication date as recorded by OpenAlex & "2001-09-01" \\
work\_type & String & OpenAlex's classification of the type of work - \href{https://developers.openalex.org/api-reference/work-types}{see options} & "review" \\
indexed\_in & List[String] & Other databases and indecies that include this work & \verb|["crossref", "pubmed"]| \\
author\_ids & List[String] & List of all OpenAlex author IDs linked to this work & \verb|["https://openalex.org/A5109948928",| \verb|"https://openalex.org/A5109891135"]| \\
author\_institution\_ids & List[List[String]] & List of all institution IDs in OpenAlex that each author was related to during the publication of the work. & \texttt{[["https://openalex.org/A5109948928",} \texttt{"https://openalex.org/I63966007"],} \dots\texttt{]} \\
author\_countries & List[List[String]] & same as \verb|author_institution_ids| but for their country code & \verb|[["https://openalex.org/A5109948928",| \verb|"US"],| \verb|["https://openalex.org/A5109891135",| \verb|"US"]]| \\
corresponding\_author\_ids & List[String] & List of OpenAlex author IDs of the corresponding authors & \verb|["https://openalex.org/A5109948928"]| \\
corresponding\_institution\_ids & List[String] & same as \verb|author_institution_ids| but only for the corresponding authors. & \verb|["https://openalex.org/I63966007"]| \\
topics & List[Mapping[String]] & List of Topic objects, with relevance score and an ID linking to the Topic records on OpenAlex. & \texttt{"[\{'id': 'https://openalex.org/T12770', 'display\_name': 'Amino Acid Enzymes...', 'score': 0.9995\}]"} \\
keywords & List[Mapping[String]] & List of keywords, as extracted by OpenAlex from the Work's related topics, with \href{https://developers.openalex.org/guides/searching\#relevance-score}{relevance score}. & \texttt{"[\{'id': 'https://openalex.org/keywords/glutamine', 'display\_name': 'Glutamine', 'score': 0.9096813\}, \dots]"} \\
locations & List[Mapping[String]] & List of Location objects describing All existing versions of this work currently available online. & \texttt{"[\{'id': '10.1093/jn/131.9.2449s', 'source': \{'id': '\dots'\}\dots\}]"} \\
biblio & Mapping (as String) & Describes bibliographic information: volume, issue, first\_page, last\_page. & \verb|"{'volume': '131', 'issue': '9',| \verb|'first_page': '2449S',| \verb|'last_page': '2459S'}"| \\
open\_access\_url & String & A URL string linking to the open access online location. & \url{https://academic.oup.com/jn/article-pdf/131/9/2449S/24012882/4w09u1s2449.pdf} \\
referenced\_works\_ids & List[String] & A list of OpenAlex Work IDs for the works referenced by this publication. & \texttt{["https://openalex.org/W107868517",} \dots, \texttt{"https://openalex.org/W6714379232"]} \\
related\_works\_ids & List[String] & A list of OpenAlex Work IDs that has benn algorithmically linked to this specific work. & \texttt{["https://openalex.org/W2521903434",} \dots, \texttt{"https://openalex.org/W1753739957"]} \\
fwci & Decimal & Field-Weighted Citation Impact (FWCI) is a performance metric calculated as the ratio of actual citations received to the global average expected for publications within the same field, year, and document type. & 4.3298 \\
openalex\_record\_date & Timestamp (as String) & Timestamp of the work's record creation in the OpenAlex database. & "2025-10-10T00:00:00.000Z" \\
openalex\_last\_update\_date & Timestamp (as String) & Timestamp of the last change done to this record in OpenAlex. & "2026-01-13T01:12:25.745Z" \\
\end{xltabular}

\section*{Technical Validation}

The dataset was evaluated through three complementary validation steps. First, we quantified the extraction yield and OpenAlex resolution rate across the six Wikipedia language editions to assess the completeness of the pipeline. Second, we verified the accuracy of identifier-based matching by comparing a random sample of locally matched records against responses from the live OpenAlex REST API. Third, we manually inspected samples of parsed templates and extracted identifiers to evaluate whether the rule-based classification and parsing procedures preserved the bibliographic information present in the original wikitext.

\subsection*{Dataset completeness and extraction yield}

In order to assess the yield of the extraction and resolution workflow, we measured the number of candidate citation templates identified in each language edition and the proportion that could be linked to OpenAlex records. Across the six language editions, the pipeline processed 11,425,232 candidate citation templates. These records represent the subset of extracted templates that passed the citation-oriented filtering stage and were therefore considered potentially relevant for bibliographic analysis.

The resolution rate varied across language editions, reflecting differences in citation practices, template conventions, and the availability of persistent identifiers in each Wikipedia community. The share of clean records, defined as records successfully matched to OpenAlex either through deterministic identifier matching or API-based resolution, ranged from 40.6\% in Japanese Wikipedia to 68.6\% in English Wikipedia. The French, Russian, and German editions showed similar resolution rates, with 55.3\%, 54.0\%, and 52.8\% of candidate templates matched, respectively. These results indicate the workflow successfully recovered structured bibliographic records across all included languages, while also showing that identifier availability differs substantially between editions.

\begin{figure}
\centering
\includegraphics[width=1\textwidth]{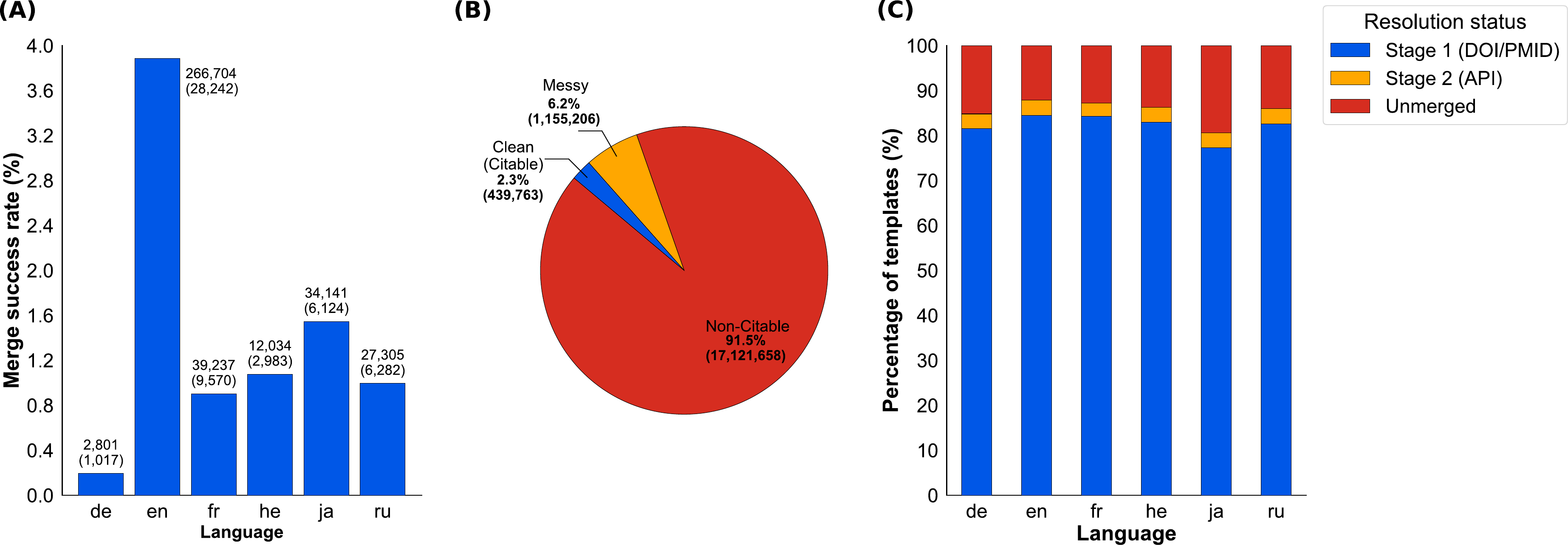}
\caption{\textbf{Completeness analysis and alignment resolution yield across the multilingual corpus.}
\textbf{(A)} Merge success rate by language edition, showing the percentage and absolute number of successfully integrated templates, with unique page counts shown in parentheses, for German (de), English (en), French (fr), Hebrew (he), Japanese (ja), and Russian (ru).
\textbf{(B)} Structural breakdown of the initial extracted template pool, showing the proportions of records retained or removed during filtering, including short-length and low-instance templates.
\textbf{(C)} Resolution status of the clean-template pool by language edition, showing the relative proportions and absolute frequencies of records resolved through Stage 1 deterministic identifier matching, Stage 2 API-based DOI resolution, or remaining unmatched.}
\label{fig:completeness_analysis}
\end{figure}

Unmatched records were retained because they might provide useful information for further research. These records include references with URLs but no persistent scholarly identifiers, incomplete manually written citations, and templates that refer to non-academic sources such as news articles, websites, or general web pages. They may also include scholarly references that are not indexed in OpenAlex or that were written in a form that could not be resolved through DOI or PMID matching. The distribution of matched and unmatched records is summarized in Fig.~\ref{fig:completeness_analysis}. Panel A reports the merge success rate by language edition, Panel B summarizes the structural filtering of the initial template pool, and Panel C separates the clean-template pool by linkage outcome, including deterministic matches, API-resolved records, and unresolved records.

\subsection*{Entity resolution and matching confidence}

The main linkage step relied on deterministic matching using persistent identifiers. To evaluate whether the local OpenAlex matching procedure assigned the correct work identifiers, we performed an independent verification against the live OpenAlex REST API. A random sample of 200 clean reference records that had been matched through the downloaded OpenAlex snapshot was selected. For each sampled record, the DOI was queried through the OpenAlex API, and the returned OpenAlex work identifier was compared with the identifier assigned by the local database join.

The API verification showed 88.5\% (177/200) agreement between the locally assigned \texttt{openalex id} and the identifier returned by the live API. This result supports the accuracy of the deterministic matching and the parallelized joining procedure. The remaining disagreements may reflect differences between the downloaded OpenAlex snapshot and the live OpenAlex database at the time of validation, changes in DOI-to-work mappings, or cases in which the live API returned a different canonical work record. Because the linkage procedure used exact DOI or PMID matching rather than title similarity, the primary risk in this stage is not semantic ambiguity but database versioning, missing identifiers, or changes in OpenAlex record consolidation.

\subsection*{Validation of template classification and parsing}

We also evaluated the rule-based template classification and identifier parsing procedures, because these steps determine which records enter the OpenAlex matching pipeline. A stratified random sample of 100 parsed templates was manually compared with the corresponding raw wikitext. Each sampled template was reviewed to determine whether the regular-expression rules assigned it to the appropriate broad category, including journal, book, web, other, or unknown. This inspection confirmed that the classification procedure generally followed the intended logic of the rule set described in Table~\ref{tab:regexp_classification}, and that records containing scholarly identifiers were routed to the appropriate processing group.

A second manual check focused specifically on identifier extraction. We randomly sampled 100 templates classified as containing DOIs or PMIDs and compared the extracted identifier strings with the original wikicode. This check was used to verify that parsing removed common formatting artifacts, including URL prefixes, brackets, template syntax, and trailing punctuation. The audit confirmed that the identifiers used for downstream OpenAlex matching were extracted with high fidelity from the source templates. These results support the reliability of the identifier-based linkage workflow, while also motivating the retention of unmatched and messy records for users who wish to apply alternative parsing or entity-resolution methods.

Both validations had a task success rate of over 98\%. 

\section*{Usage Notes}
The following notes are provided to assist researchers in accessing, processing, and effectively reusing this multilingual Wikipedia academic reference dataset. This section first introduces a dedicated interactive web application designed for non-technical exploration and auditing of the cross-matched records. It then outlines computational recommendations for handling the large-scale Parquet files using single-instance or distributed processing frameworks. Furthermore, it details the known methodological limitations of the dataset, such as its static nature and editorial noise. Finally, it highlights opportunities for future data enrichment, offering guidance on utilizing advanced natural language processing techniques to recover unmerged citations and suggesting methods for mapping templates to their specific structural placement within Wikipedia article sections.

\subsection*{Interactive Wikipedia-OpenAlex exploration and analytics platform}
To facilitate accessible exploration and auditing of the cross-matched reference dataset 
by non-technical researchers, bibliometricians, and open-science evaluators, we developed a 
dedicated graphical user interface (GUI). The interface abstracts complex relational database 
queries behind an intuitive dashboard, completely removing the requirement for programmatic 
skills in Python, R, or SQL. The platform was built using the open-source Streamlit framework 
and is publicly hosted via the HuggingFace \cite{wolf_2020_transformers} App cloud infrastructure at 
\url{https://huggingface.co/spaces/ArBert/wiki_oa_portal}, requiring no local installation or software 
dependencies from the end-user.

\begin{figure}[!ht]
    \centering
    
    \begin{minipage}[t]{0.05\textwidth}
        \textbf{(A)}
    \end{minipage}
    \begin{minipage}[c]{0.7\textwidth}
        \includegraphics[width=\textwidth]{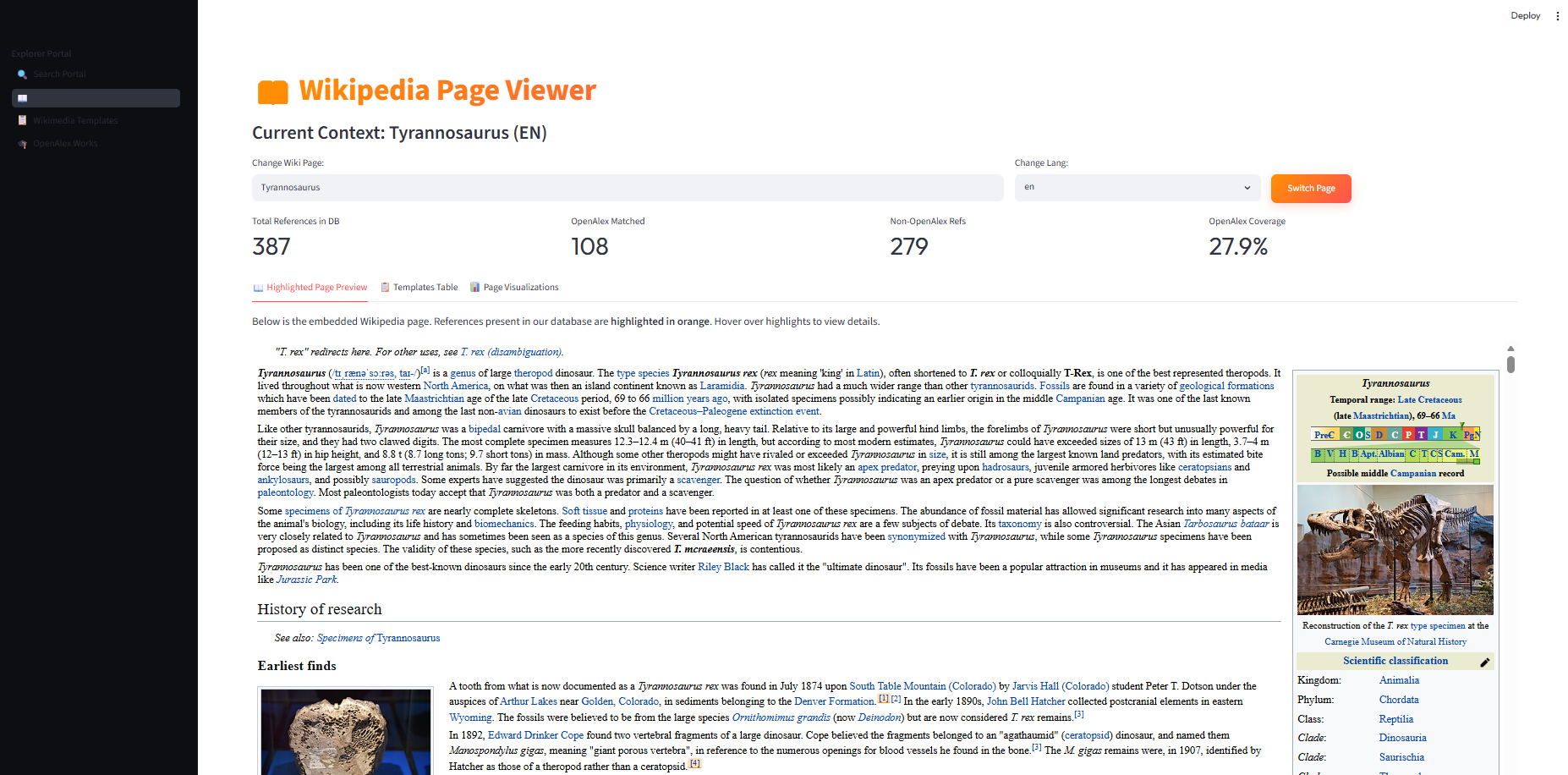}
    \end{minipage}
    
    \vspace{0.5cm}
    
    \begin{minipage}[t]{0.05\textwidth}
        \textbf{(B)}
    \end{minipage}
    \begin{minipage}[c]{0.7\textwidth}
        \includegraphics[width=\textwidth]{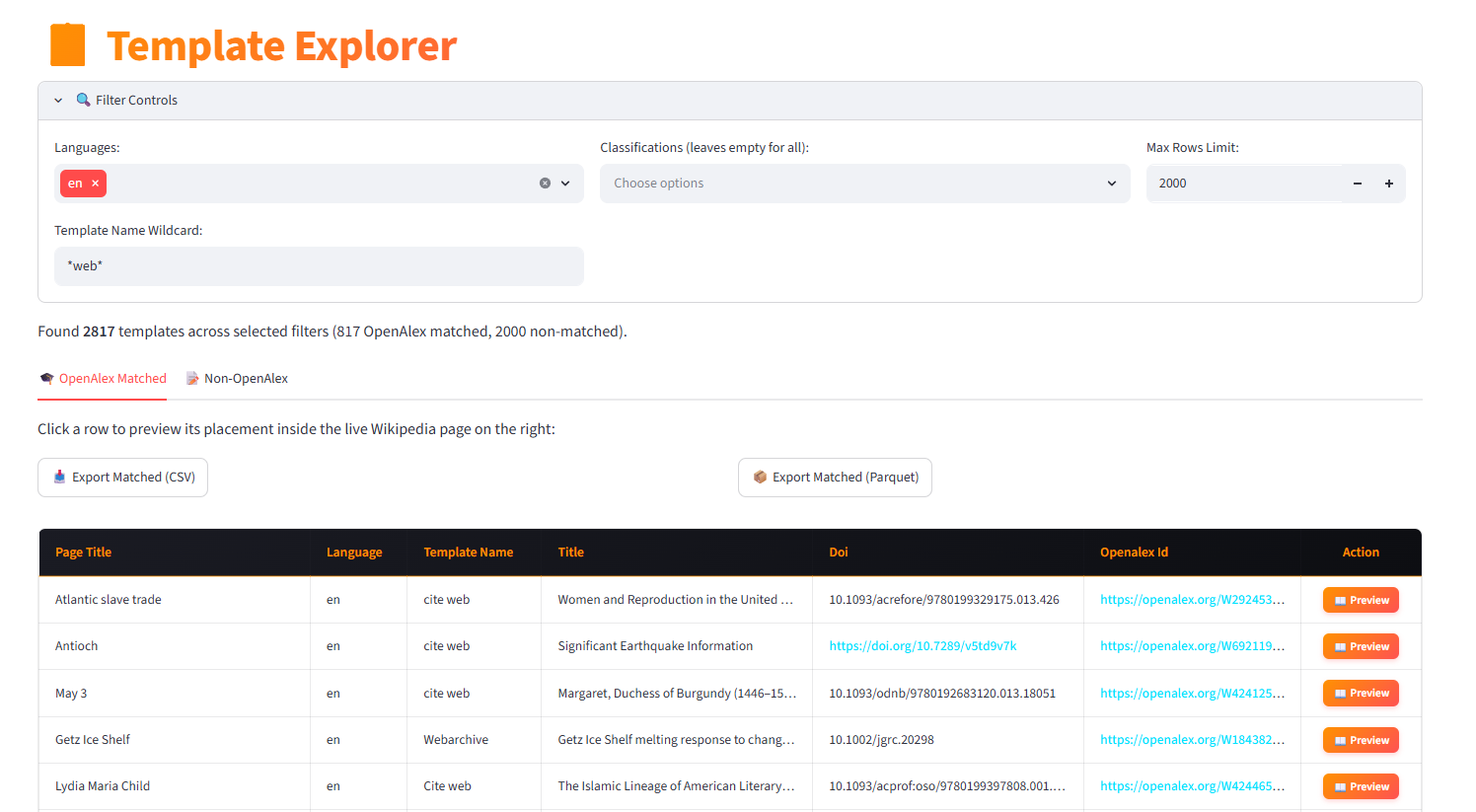}
    \end{minipage}
    
    \vspace{0.5cm}
    
    \begin{minipage}[t]{0.05\textwidth}
        \textbf{(C)}
    \end{minipage}
    \begin{minipage}[c]{0.7\textwidth}
        \includegraphics[width=\textwidth]{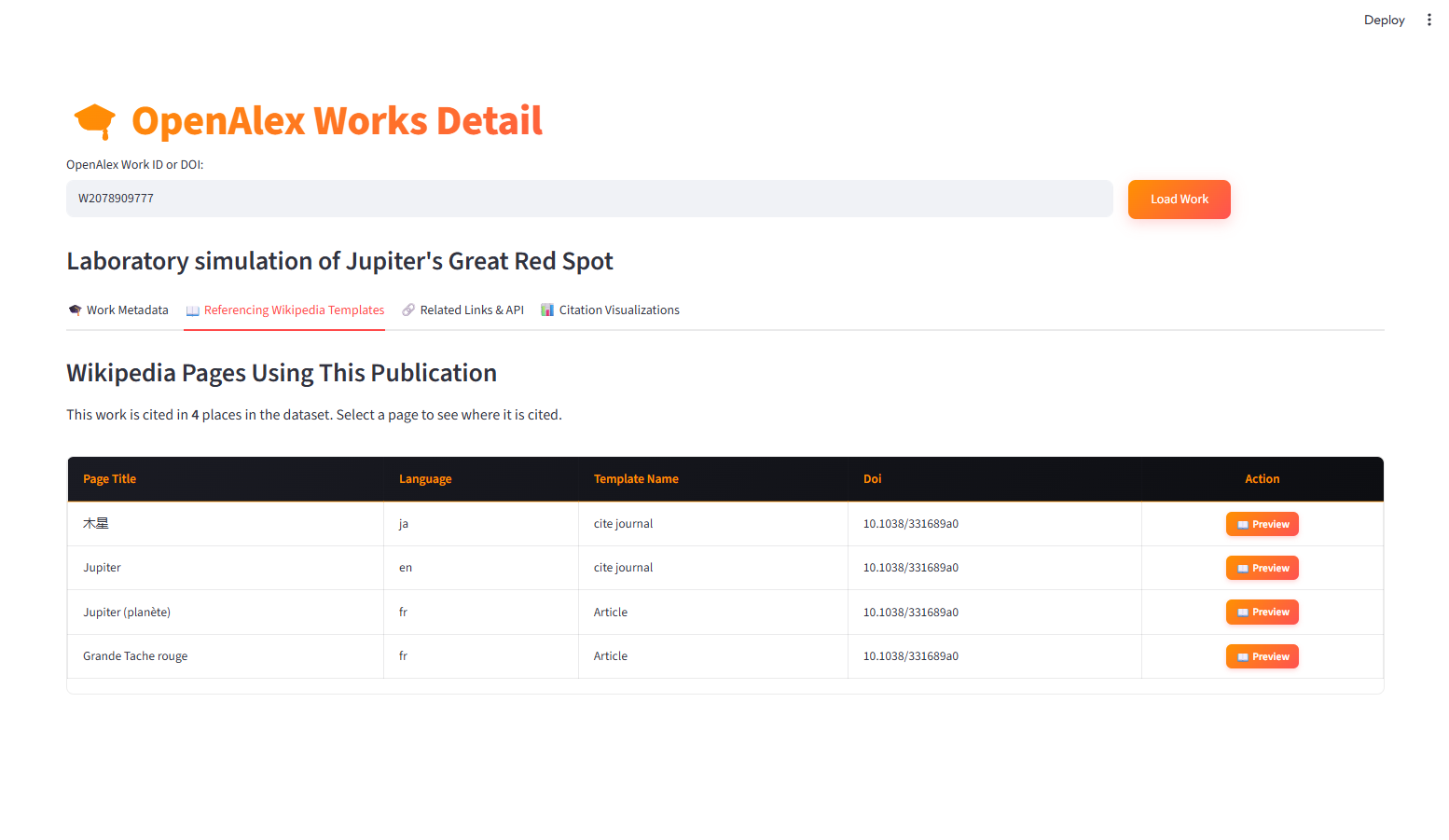}
    \end{minipage}

\caption{ Selected screenshots of the interactive exploration and analytics platform. \textbf{(A)} The Wikipedia Page Viewer and Live Auditing Tool allows users to select a Wikipedia article across six language editions to view all embedded reference templates and their highlighted locations within the rendered article text. \textbf{(B)} The Cross-Project Template Explorer and Export Portal, demonstrating how users can filter templates based on specific parameters, retrieve dataset instances, and perform basic analyses or data exports. \textbf{(C)} The Deep OpenAlex Works Detail Console provides exploration options for specific OpenAlex works, retrieving publication-level metadata alongside all associated Wikimedia template linkages.}
\label{fig:platform}

\end{figure}

The web application is organized around three exploratory pathways available through the sidebar navigation interface. The first pathway, the Cross-Project Template Explorer and Export Portal, supports broad filtering of citation data across Wikipedia language editions. Users can restrict the dataset using exact string filters, such as language codes, or wildcard searches targeting specific template structures, such as templates containing the term \texttt{web}. The interface separates OpenAlex-matched records from non-OpenAlex records and presents the results in interactive tables. Filtered subsets can then be exported as flattened CSV(\textbf{C}omma \textbf{S}eparated \textbf{Values}) files or Apache Parquet files for downstream analysis. The second pathway, the Wikipedia Page Viewer and Live Auditing Tool, supports article-level contextualized inspection. For any selected Wikipedia page the interface parses the current article text and highlights the citations present in the dataset. Reports summary measures are also presented, such as total citation counts, citation density, and OpenAlex coverage, provided within tables and visual summaries of reference-level statistics, including the distribution of open-access matching and the most frequently used reference templates on the page. The third pathway, Deep OpenAlex Works Detail Console, provides detailed information for individual scholarly works selected through \texttt{View Work} links or queried by OpenAlex Work ID or DOI. This module retrieves publication-level metadata, including publication dates, Field-Weighted Citation Impact, DOI and PMID identifiers, and related OpenAlex entities such as authors, venues, and connected works. It also exposes the underlying API response in an interactive JSON panel, allowing users to inspect or download the raw metadata returned for a selected work. Fig. \ref{fig:platform} presents several selected screenshots of the interactive exploration and analytics platform.

\subsection*{Data processing and analysis recommendations}
The dataset is provided in Apache Parquet format to ensure high-performance columnar storage, robust schema enforcement, and efficient compression. Given the multi-gigabyte scale of the full multilingual corpus, we recommend utilizing computational tools tailored to the user's specific infrastructure:
\begin{itemize}
    \item \textbf{Single-instance analysis:} For localized exploration or analysis of specific language subsets, we recommend the \texttt{polars} library. \texttt{Polars} is optimized for high-performance, single-instance processing of Parquet files with a memory-efficient API.
\end{itemize}
\begin{lstlisting}[caption={Example: Load and filter with Polars}]
import polars as pl
# Load and filter by language
df = pl.scan_parquet("data/*.parquet")
en_data = df.filter(pl.col("language") == "EN").collect()
\end{lstlisting}
 \begin{itemize}
    \item \textbf{Distributed and parallel processing:} For large-scale studies covering the entire multilingual corpus, we recommend utilizing distributed computing frameworks. \texttt{Apache Spark} provides robust support for massive, distributed datasets \cite{spark2016}, while \texttt{Dask} offers a flexible, native-Python environment to parallelize workflows across multi-core systems \cite{rocklin2015dask}.
\end{itemize}
\begin{lstlisting}[caption={Example: Distributed loading with Dask}]
import dask.dataframe as dd
# Distributed loading and aggregation
ddf = dd.read_parquet("data/*.parquet")
entity_counts = ddf.groupby("entity_type").size().compute()
\end{lstlisting}

\subsection*{Dataset Limitations}
Researchers should consider several constraints when using this dataset. First, the present release is limited to specific Wikipedia language editions. The accompanying open-source pipeline can be adapted to additional Wikipedia dumps in English only, at this point. Second, the dataset represents a static snapshot of Wikipedia and OpenAlex metadata. Studies of temporal change, such as analyses of citation patterns evolution over time \cite{benjakob_clockwork_2018,benjakob2023crispr,simons_heroes_2024}, would require additional aggregation of multiple dumps from different time points. Third, the dataset is primarily linked to the \texttt{works} entity in OpenAlex. While identifiers for related entities such as authors, institutions, and sources are provided where available, the full metadata for these linked entities is not included in this record. Users requiring more detailed information about these entities should resolve them through the OpenAlex REST (REpresentational State Transfer) API or complete OpenAlex database snapshots. Finally, Wikipedia citation metadata is shaped by heterogeneous editorial practices, and is in general collaboratively edited by human contributors and human-configured bots. Therefore, reference templates may contain formatting variation, typographical errors, missing fields, and non-standard parameter values. Although the processing pipeline we desinged is aimed at cleaning and classifying these records, noise and structural inconsistencies that are characteristic of crowd-sourced metadata can still occur.

\subsection*{Opportunities for future data enrichment}
The companion repository \texttt{multilang\_wiki\_all\_non\_matched\_refs.parquet} contains all template records that were classified as \say{messy} or \say{non-citable} and subsequently excluded from our initial OpenAlex integration. We encourage researchers to apply more sophisticated natural language processing (NLP) and entity resolution techniques to this subset. Specifically, advanced semantic similarity models, such as transformer-based embedding approaches (e.g., SBERT \cite{wang_sbert_2020} and SimCSE \cite{gao_2021_simcse}) or large language model (LLM)-based parsing \cite{xu_llm_survey_2024}, could be employed to disambiguate unstructured title and author metadata, thereby recovering additional valid citations. This subset acts as an optimal testing ground for creating and evaluating new entity resolution workflows aimed at reducing data loss within multilingual bibliometric corpora.

Another promising avenue for enrichment involves capturing the contextual placement of templates within the article structure. Currently, our extraction pipeline processes wikitext at the aggregate page level, meaning the dataset is agnostic to a template's specific location within an article (e.g., the introductory lead, a \say{History} section, etc.). Future work could expand the parsing logic to map extracted templates to their corresponding section headers, building on methodologies established in prior research \cite{singh_wikids_sections_2021}. Incorporating this structural metadata would enable researchers to analyze section-specific template distributions, offering deeper insights into editorial practices, citation density, and the specific types of metadata prioritized across different thematic sections of a page.

\section*{Declarations}
\subsection*{Data Availability}
The original data presented in the study are openly available in Zendo at \url{https://doi.org/10.5281/zenodo.20677668} \cite{stoliarsky2026multilingual}. 

\subsection*{Code Availability}
The custom code used to scrape Wikipedia and cross-reference the OpenAlex database is available at \url{https://github.com/ArieStoli/MultilangWikiAcademicUsage}. The repository includes a detailed \texttt{README.md} file that outlines all required software dependencies, package versions (e.g., Python 3.11, wikitextparser 0.56.4, polars 1.38), and the specific execution parameters required to reproduce the dataset pipeline.

\section*{Acknowledgements}
The authors thank Meirav Har-Even for her quality assurance assistance and administrative work. 

\section*{Author Contributions}
Arie Stoliarsky: Conceptualization, Methodology, Software, Formal analysis, Investigation, Data Curation, Writing - Original Draft, Visualization. \\ 
Rona Aviram: Conceptualization, Validation, Writing - Review \& Editing, Supervision. \\
Teddy Lazebnik: Conceptualization, Resources, Writing - Review \& Editing, Supervision, Project administration.

\section*{Competing Interests}
The authors declare no competing interests.

\section*{Funding}
This research received no external funding

\section*{References}

\end{document}